# XDOTP16: A Packed-INT16 Dot-Product Custom Instruction for a Five-Stage RISC-V Pipeline on a Zynq UltraScale+ FPGA

Yu-Chen Chao*, Chi-Chia Tseng, and How-Rern Lin

*Department of Computer Science and Information Engineering, Providence University, Taichung, Taiwan*

chao0509chao@gmail.com, cx5mazdattt@gmail.com, hrlin@pu.edu.tw

***Abstract*—This paper presents XDOTP16, a custom RISC-V instruction that computes the dot product of two packed pairs of signed 16-bit integers, and its integration into a five-stage pipelined processor that implements a subset of RV32I on a Zynq UltraScale+ FPGA (PYNQ-ZU). The operation itself matches the existing CORE-V instruction cv.dotsp.h, which we found only after implementation; the contribution is an end-to-end, measured integration into a small core. XDOTP16 is an R-type instruction in the custom-0 opcode space that executes in a single cycle in the EX stage on two DSP48E2 slices; the existing forwarding and hazard logic is reused without modification. The core also supports the Zbb bit-manipulation extension and the MUL instruction of RV32M. It is packaged as an AXI4-Lite IP and controlled from Python on the processing system. Verification combines an independently written Python ISA reference model with 12 directed testbenches, 64 riscv-arch-test cases, mutation testing, and cycle-by-cycle trace comparison on the board, and we report which layer exposed each problem we found. In RTL simulation, XDOTP16 speeds up dot-product, FIR, and 8×8 matrix-multiplication kernels by 1.53–1.81× over a scalar MUL-and-ADD baseline, entirely by shortening the dynamic instruction stream; per-repetition cycle counts measured on the board differ from simulation by at most 0.021%. A controlled out-of-context ablation over 12 implementation runs shows that the instruction costs two DSP48E2 slices, changes LUT and register counts by less than 1.5% at 100 MHz, and is not on the critical path. The full system meets timing at 100 MHz with a worst negative slack of +1.979 ns.**

## I. INTRODUCTION

Multiply–add operations on 16-bit integers are common in signal-processing filters and in quantized neural-network inference. A scalar RV32 core executes such a kernel with at least one multiply and one add per element, even though each 32-bit register could hold two 16-bit operands. Domain-specific instructions are a well-established way to recover this efficiency [1], and the RISC-V ISA reserves major opcodes for custom extensions [2].

We follow one such instruction through the whole design flow of a small soft processor, from semantics and encoding through pipeline integration and verification to measuring both its benefit and its cost on hardware. The base design, a five-stage pipelined core on a PYNQ-ZU board with a Zynq UltraScale+ MPSoC, implements a subset of RV32I, the Zbb bit-manipulation extension [3], and the MUL instruction of RV32M. The added instruction, XDOTP16, multiplies two pairs of packed signed 16-bit values and returns the sum of the two products.

The operation itself is not new: it is already provided on RISC-V by cv.dotsp.h in the CORE-V extensions [4], [5], and matches Arm’s SMUAD except for the overflow flag [6]. We designed XDOTP16 without being aware of cv.dotsp.h and learned of the overlap only after the implementation was complete, so we do not claim the operation or its semantics as a contribution. Our contribution is an end-to-end, measured account of adding it to a small core:

- the integration of a packed-INT16 dot-product instruction (XDOTP16) into a five-stage FPGA pipeline without changes to the forwarding or hazard logic;
- a four-layer verification flow, together with evidence of gaps in individual layers and of which layer exposed each problem we found;
- a benchmark comparison with explicit fairness controls, cross-checked on the board with a timing method that needs no hardware cycle counter; and
- a controlled ablation over 12 out-of-context implementation runs that separates the area and timing cost of XDOTP16 from unrelated design changes.

Section II reviews related work, and Section III describes the processor, the instruction, and the system around it. Section IV presents the verification flow and Section V the evaluation. Section VI reports three problems that appeared only on the board, and Section VII discusses limitations and concludes.

## II. RELATED WORK

### *A. Open-Source RISC-V Cores for FPGAs*

Several open-source RISC-V cores target FPGAs. PicoRV32 is a size-optimized core that takes about four cycles per instruction on average [7]; VexRiscv is generated from SpinalHDL and configured through plugins [8]; and Ibex is a small RV32 core with a mature verification environment [9]. These designs are more complete than ours. Ours is a smaller, hand-written design that implements only an ISA subset, which keeps every pipeline and verification decision visible.

### *B. Packed Dot-Product Instructions*

Arm’s SMUAD sums two signed 16×16 products and sets the Q flag on overflow [6]. RISC-V’s packed-SIMD P extension is still a working draft [10], so XDOTP16 is not based on it. On RISC-V, the DSP extensions of the RI5CY core [4], now maintained as CV32E40P [5], already include cv.dotsp.h, which computes the same result as XDOTP16 and, apart from the overflow flag, as SMUAD. XDOTP16 differs from cv.dotsp.h mainly in its encoding and opcode space (custom-0 rather than custom-3), and from SMUAD only in that it sets no flag: its 32-bit result simply wraps around, and, as in SMUAD, rd is not accumulated. These choices keep XDOTP16 a plain two-source R-type instruction.

### *C. Verifying a Processor Core*

The riscv-arch-test suite [11] checks ISA-level behavior. Each test writes a memory region, its signature, which is compared word by word with a reference signature. Such tests establish what each instruction computes; they are not designed to create particular pipeline hazards. Mutation testing [12] injects small artificial faults and checks whether the tests fail, which measures how well a test suite detects faults. We apply it to the RTL to see which kinds of faults the arch-test suite detects on our core and which it misses (Section IV-C).

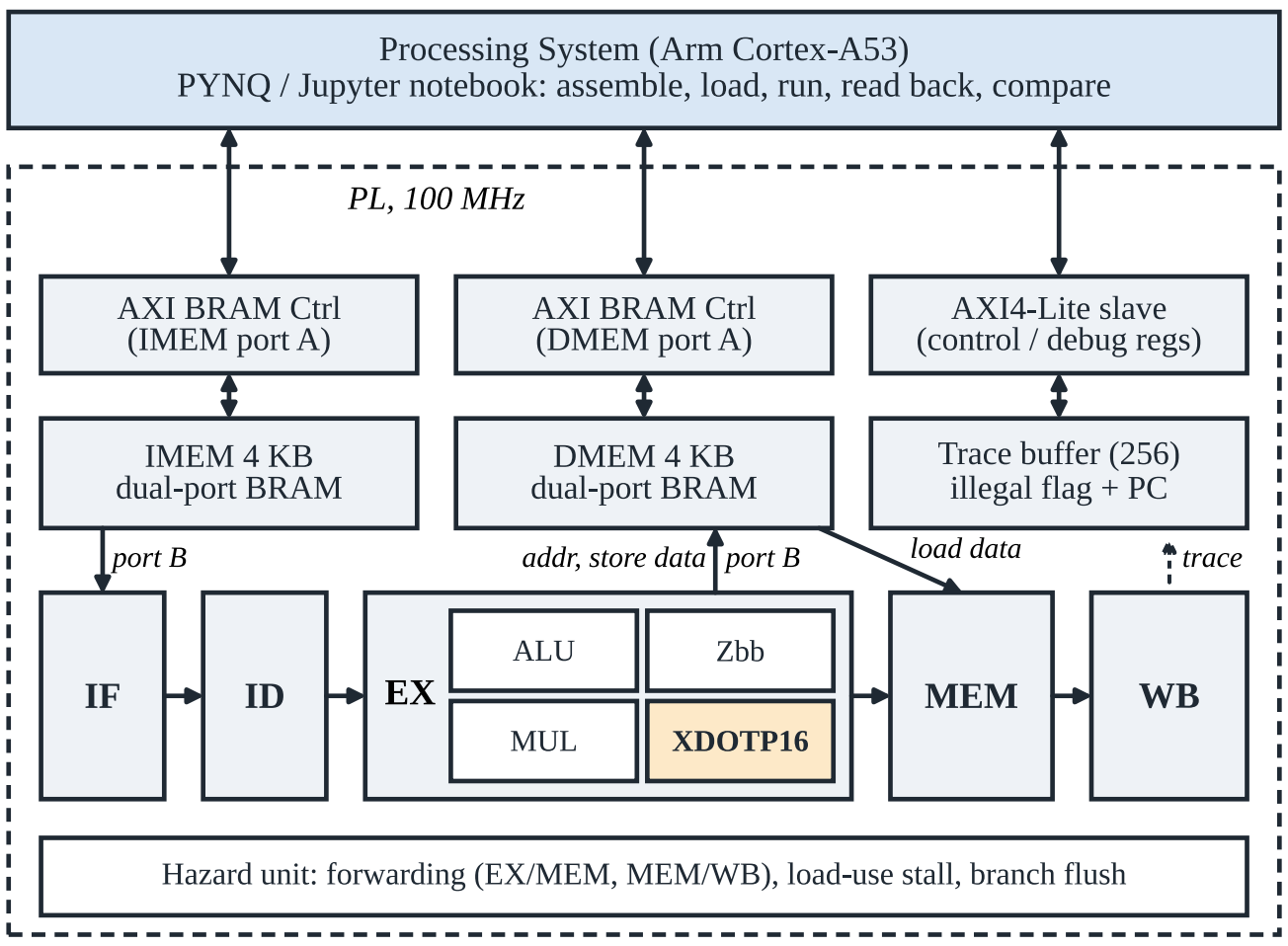

Fig. 1. System overview. The PS loads programs through AXI BRAM controllers and controls the core through AXI4-Lite registers. XDOTP16 sits beside the ALU, Zbb unit, and multiplier in EX.

## III. Processor Design

### *A. Pipeline and Hazard Handling*

Fig. 1 shows the core within the overall system. It uses the IF, ID, EX, MEM, and WB stages of the classic RISC pipeline [13], and operands are forwarded to EX from the EX/MEM and MEM/WB registers. EX/MEM takes priority because it holds the newer value. A load still in MEM is never forwarded, since its data is not yet available, and x0 is never forwarded either. When an instruction reads the register loaded by the instruction just ahead of it, the pipeline stalls for one cycle: the PC and the IF/ID register hold, and a bubble enters EX. The hazard unit compares only the source registers that the dependent instruction actually uses. Branches and jumps are resolved in EX; a taken branch or jump flushes the two younger instructions.

The instruction and data memories are synchronous block RAMs (BRAMs): read data appears one cycle after the address, so the core drives both addresses one cycle early. IF presents the next PC as the IMEM address so that each instruction arrives together with its PC. During a stall the next PC equals the current one and the BRAM simply rereads the same word. A dedicated adder in EX computes load and store addresses (rs1 + immediate), so the DMEM address does not lengthen the MUL/ALU path; load data arrives in MEM. Stores commit in EX, which is safe because the instruction in EX is never speculative: branches resolve in EX and flush only younger instructions, so a load directly behind a store reads the new value without a bypass. When we introduced the synchronous memories (IP version 1.5), we compared the cycle-by-cycle traces of the previous and the new design on 41 programs for 1,500 cycles each; all traces were identical.

### *B. Instruction Subset and Illegal Instructions*

Table I lists the supported instructions. LW and SW are the only memory instructions. The 18 Zbb instructions are andn, orn, xnor, clz, ctz, cpop, max, maxu, min, minu, sext.b, sext.h, zext.h, rol, ror, rori, orc.b, and rev8; RORI shares the ROR datapath, so the Zbb unit implements 17 operations. MUL returns the low 32 bits of the product.

Table I
Supported and Unsupported Instructions

| Group | Supported | Not supported |
| --- | --- | --- |
| RV32I arithmetic | Register and immediate forms, LUI, AUIPC | — |
| Branches, jumps | BEQ, BNE, BLT, BGE, BLTU, BGEU, JAL, JALR | — |
| Loads, stores | LW, SW | LB, LBU, LH, LHU, SB, SH |
| RV32M | MUL (low 32 bits) | MULH, MULHSU, MULHU, DIV, DIVU, REM, REMU |
| Zbb | 18 instructions (17 operations) | — |
| Custom-0 | XDOTP16 | Accumulating form |
| Other | FENCE (as NOP; sets illegal flag) | ECALL, EBREAK, CSR instructions |

Unsupported instructions execute as NOPs and set the sticky illegal-instruction flag.

An unimplemented opcode or funct combination, including the SYSTEM opcode, executes as a NOP: it writes neither registers nor memory, sets a sticky illegal-instruction flag, and records the PC of the first such instruction. Unsupported instructions are thus observable rather than undefined. FENCE currently also takes this path. Only a valid instruction in EX sets the flag; wrong-path instructions are flushed before they leave ID, so speculative fetches are never reported. The EX stage holds the ALU, the Zbb unit, the multiplier, and the XDOTP16 unit, whose outputs are selected onto a single result bus.

### *C. The XDOTP16 Instruction*

XDOTP16 treats each 32-bit source register as two signed 16-bit lanes (Fig. 2) and computes

$$rd = s(\text{rs1}[15{:}0]) \cdot s(\text{rs2}[15{:}0]) + s(\text{rs1}[31{:}16]) \cdot s(\text{rs2}[31{:}16]) \tag{1}$$

where $s(\cdot)$ denotes sign extension. The sum keeps its low 32 bits (wrap-around); no flag is set, and the previous value of rd is not accumulated. The instruction uses the R-type format in the custom-0 major opcode (0001011) with funct7 = 0000000 and funct3 = 000; all other funct values under custom-0 decode as illegal. For example, xdotp16 x5, x6, x7 encodes to 0x0073028B.

We deliberately deferred an accumulating form (rd += …). It would need a third register-file read and a third forwarded operand; that would change the hazard logic and, we expect, lengthen the EX-stage path that already limits the clock. Because XDOTP16 without accumulation writes back exactly like ADD, forwarding and hazard detection apply unchanged; accumulation in software costs one extra ADD. Each 16×16 product maps to one DSP48E2 slice [14], and the instruction completes in EX in a single cycle. Listing 1 shows the RTL and the corresponding function of an independently written Python ISA reference model (the golden model), described in Section IV-A.

Listing 1. XDOTP16 in the RTL (alu.v) and in the Python golden model (rv32i_model.py); the Python line is wrapped.

```
// XDOTP16: rd = A[15:0]*B[15:0] + A[31:16]*B[31:16]
wire signed [15:0] xa0 = A[15:0];
wire signed [15:0] xa1 = A[31:16];
wire signed [15:0] xb0 = B[15:0];
wire signed [15:0] xb1 = B[31:16];
wire signed [31:0] xp0 = xa0 * xb0;
wire signed [31:0] xp1 = xa1 * xb1;
wire        [31:0] xdot_result = xp0 + xp1;

def xdotp16(a, b):
    return (sx(a & 0xFFFF, 16) * sx(b & 0xFFFF, 16)
          + sx(a >> 16, 16) * sx(b >> 16, 16)) & M32
```

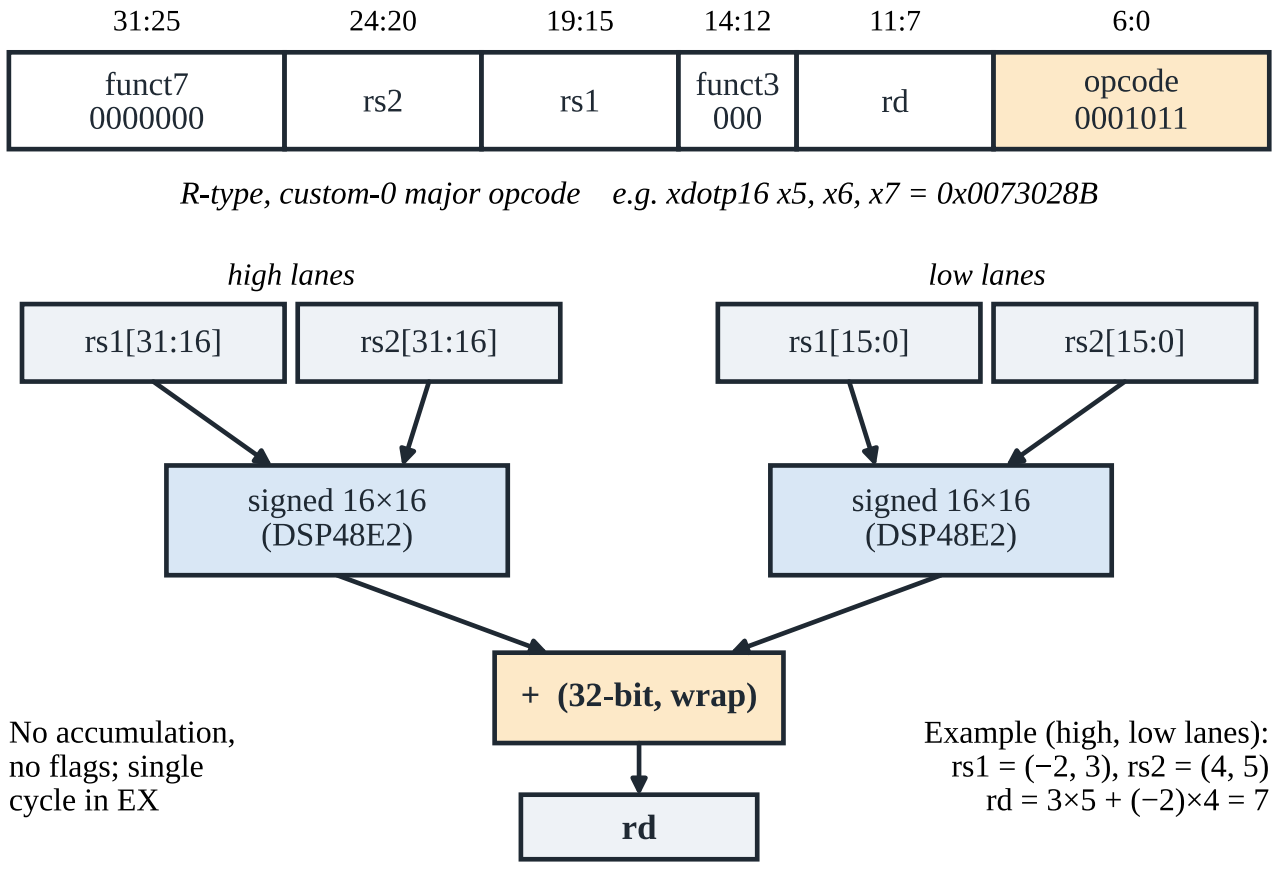

Fig. 2. XDOTP16 encoding (top) and datapath (bottom). Each signed 16×16 product uses one DSP48E2 slice, and the 32-bit sum wraps around.

### *D. System Integration*

As shown in Fig. 1, the core is packaged as an AXI4-Lite IP in the programmable logic (PL) of the XCZU5EG device. The 4 KB instruction and data memories are separate Block Memory Generator [15] instances, configured as true dual-port RAMs of 1,024 32-bit words with byte writes enabled, no output register, and the Write First operating mode. The processing system (PS) reaches port A of each memory through an AXI BRAM Controller [16]. Because the core uses port B directly, it never waits on AXI. The control and debug registers (Table II) are at 0x8000_0000; the PS sees IMEM at 0x8001_0000 and DMEM at 0x8002_0000.

TABLE II
AXI4-LITE CONTROL AND DEBUG REGISTERS

| Offset | Name | Function |
|---|---|---|
| 0x00 | CTRL | Write 0: reset; 0x2: reset and arm trace; 0x1: run |
| 0x04 | PC | Current PC |
| 0x08 | WBD | Latest write-back data |
| 0x0C | DMEM | DMEM read data seen by the core |
| 0x10 | T_STATUS | Trace full (bit 31), entries captured (bits 8:0) |
| 0x14–0x20 | T_IDX … T_META | Trace read index; PC, data, rd, and write enable of that entry |
| 0x24 | ILLEGAL | Sticky illegal-instruction flag |
| 0x28 | ILLEGAL_PC | PC of the first illegal instruction |
| 0x2C | FEATURE | Bit 0 illegal registers, 1 MUL, 2 XDOTP16, 4 external BRAM (reads 0x17) |

Once armed, the trace buffer samples {PC, write-back data, rd, write enable} every cycle until its 256 entries are full. A Python notebook running under PYNQ [17] on the PS holds the core in reset, loads the program and data, and reads the program back to confirm it. It then arms the trace, starts the core, and polls the PC; at the end it reads back the trace, the illegal-instruction registers, and DMEM.

## IV. VERIFICATION

Table III summarizes the four verification layers, and Section VI-D review which layer exposed each problem we found.

TABLE III
VERIFICATION LAYERS AND RESULTS

| Layer | Scope | Result |
|---|---|---|
| Golden model + 12 directed TBs | BRAM timing, hazards, 40 dependent programs | All pass |
| riscv-arch-test (simulation) | 64 tests: RV32I 38, RV32M 8, Zbb 18 | 51/51 supported pass; 13 unsupported |
| Mutation testing | 10 injected faults | 9 caught by arch-test; 1 by directed TBs |
| On-board, 100 MHz | Functional / benchmark items | 52/52, 24/24 |

### *A. Golden Model and Directed Testbenches*

The golden model produces, for each program, the expected sequence of (rd, value) write-backs and the final register and memory state. The golden model and the RTL were written separately: for XDOTP16, the model sign-extends and multiplies Python integers, whereas the RTL uses signed wires mapped to DSP slices (Listing 1). Agreement between them raises confidence, but a misreading of the specification shared by both would go unnoticed. This is why the external references of Sections IV-B and IV-D are needed.

Twelve directed testbenches check the RTL against this model or against hand-derived expected values. They cover the pipeline as a whole, JALR, branches, a load whose result feeds a branch, illegal instructions, the Zbb unit, 40 programs with dense data dependences that use MUL and XDOTP16, the board test program, the synthesized default contents of IMEM, synchronous BRAM read timing, PS writes during execution, and the complete AXI and block-memory system. To exercise sign extension and wrap-around, the XDOTP16 test data include negative operands and products that exceed the 16-bit range. Because XDOTP16 is outside the scope of riscv-arch-test, these testbenches and the board tests are its only checks; Section IV-C shows that two of these testbenches catch injected XDOTP16 faults.

### *B. riscv-arch-test*

We run 64 tests in simulation: the 38 RV32I and 8 RV32M tests of the old-framework-2.x branch of riscv-arch-test, which come with reference signatures, and the 18 Zbb tests of release 3.9.1, which do not [11]. Each test is linked for a Harvard memory map with 2 MB each of instruction and data memory. It runs on the RTL, whose internal memories are enlarged to match, until EX reaches the final self-loop; the simulation then runs 30 more cycles to drain pending stores and dumps the signature region for comparison.

For Zbb, the reference signatures come from running the same ELF files on QEMU 8.2.2 [18] with Zbb enabled. We check this reference first: the 46 RV32I and RV32M tests are also run on QEMU, and all 46 QEMU signatures match the official ones. Table IV breaks down the results. All 51 tests within the supported subset pass, with 18,512 signature words compared in total; the longest, bgeu-01, runs for 10,463 cycles. The other 13 exercise unimplemented instructions and fail as expected. Because FENCE executes as a NOP, fence-01 passes with the illegal flag set.

TABLE IV
RISCV-ARCH-TEST RESULTS BY SUITE (SIMULATION)

| Suite | Tests | Pass | Expected fail | Reference |
|---|---|---|---|---|
| RV32I | 38 | 32 | 6 (byte/half loads, stores) | Official |
| RV32M | 8 | 1 (mul) | 7 (mulh*, div*, rem*) | Official |
| Zbb | 18 | 18 | 0 | QEMU 8.2.2 |
| Total | 64 | 51 | 13 | |

### *C. Mutation Testing*

We inject ten single faults into copies of the RTL and run the arch-test cases related to each; nine faults are detected (Table V). With the load-use stall disabled, only lw-align-01 and sw-align-01 are run for this fault, and both pass; two of our directed testbenches catch it (5 and 48 failing checks). ISA-level tests alone therefore did not expose this pipeline-hazard bug in our flow. Of the two testbenches that catch it, one checks the timing of synchronous BRAM reads, including stalls, and the other runs 40 programs with dense data dependences. We also injected faults to check the directed testbenches themselves. With MUL computing A + B, tb_zbb_prog fails; with XDOTP16 computing the difference of the two products, or with its upper half miswired, both tb_zbb_prog and tb_board_program fail; and the system testbench detects four memory-interface faults: stores that write only the low byte, a word instead of a byte address on DMEM, IMEM addressed with the current instead of the next PC, and a wrongly enabled IMEM write. Ten faults are not a complete fault model; we use the result only to show where the arch-test layer has a gap.

TABLE V
MUTATION TESTING: INJECTED FAULTS AND FAILING ARCH-TEST CASES

| Injected fault | Failing arch-test cases |
| --- | --- |
| SUB executes as ADD | sub-01 |
| SRA performs a logical shift | sra-01, srai-01 |
| SLTU uses a signed comparison | sltu-01, sltiu-01 |
| SLL uses only 4 shift-amount bits | sll-01, slli-01 |
| MUL returns A + B | mul-01 |
| BLTU uses a signed comparison | bltu-01 |
| BGE behaves as BGT | bge-01 |
| MEM/WB forwarding of operand A disabled | add-01, and-01, xor-01 |
| Zbb clz result has one wrong bit | clz-01 |
| **Load-use stall disabled** | **None** (lw-align-01 and sw-align-01 pass; caught by tb_bram_timing and tb_zbb_prog: 5 and 48 failing checks) |

### D. On-Board Tests

The notebook compares the write-back sequence in the per-cycle hardware trace with the golden model entry by entry, which pinpoints the cycle at which they first diverge. It also rebuilds the final values of x1–x31 from the trace for a second comparison. With the PL clock set to 100 MHz, the final IP passes all 52 functional test items and all 24 benchmark test items. Table VI groups the functional items. The T items test the core itself; the L items, added with the PS memory interface, test loading and reading memories from the PS. Item counts are the notebooks’ own bookkeeping units: they are not instruction counts, and counts from different notebooks cannot be added.

TABLE VI
ON-BOARD FUNCTIONAL TEST ITEMS (52 IN TOTAL)

| Items | What is checked |
| --- | --- |
| T1–T3 | Reset and run control; PC returns to 0; five reset/run cycles give the same result |
| T4 | Full 256-entry trace; 102 write-backs match the model; PCs aligned and in range; run ends in the spin loop; x1–x31 rebuilt from the trace match |
| T5–T6 | Rerunning, and running again after reset, reproduce the trace exactly |
| T7 | Per-instruction results: Zbb (including rori), MUL (11), XDOTP16 (10) |
| T8 | Illegal flag: cleared by reset, set and sticky, first PC 0x1F4, same PC on rerun |
| L1–L3 | FEATURE = 0x17; IMEM holds the 136-word board program and NOPs; PS writes and reads back a 1,024-word DMEM pattern |
| L4–L6 | Programs loaded by the PS: write-backs and the whole DMEM match the model |
| L7 | 40 programs loaded in turn: 8,470 write-backs and 1,529 DMEM words compared |
| L8–L9 | PS reads DMEM while the core runs; board program restored, PC ends in the spin loop |

### E. Reproducibility

Scripts generate the test programs, expected results, and benchmark programs, and the benchmark generator runs each program on the golden model as a built-in check. The arch-test and mutation runs are scripted, and the arch-test run writes a machine-readable summary. On 21 October 2026, we cloned the test suites again on a separate Ubuntu machine in our laboratory, with an independently installed toolchain, and reran all 64 arch-test cases. For every test, the status, cycle count, illegal flag, and number of mismatching signature words were identical to those of the development environment. Board reports are saved as JSON files with a timestamp. The benchmark and concurrent-access reports also record the PL clock read back on the board, and the concurrent-access report records the SHA-256 hashes of the bitstream and hardware-description files, so that a result can be traced to one build.

## V. EVALUATION

### A. Benchmark Methodology

We use three kernels on signed int16 inputs with int32 results. dot computes a 128-element dot product, eight elements per loop iteration (16 iterations). fir computes 16 outputs of an 8-tap filter, $y[n] = \Sigma\, h[k] \cdot x[n+k]$ over the eight taps $k$, two outputs per iteration. matmul multiplies two 8×8 matrices, with B stored transposed and two outputs per inner loop. dot and fir perform 128 multiply–accumulates (MACs) each, and matmul 512. Loading is not timed, because the PS writes the inputs into DMEM beforehand; setup inside the kernel (pointers and constants) is.

Each kernel is written four ways and run on the same core and bitstream; only the program changes. S0 keeps one int16 per word and uses MUL and ADD; S1 packs two int16 values per word and unpacks them with shifts; S2 is like S1 but unpacks with the Zbb sext.h instruction; and X packs and uses XDOTP16 (Listing 2). All four versions pass through the same list scheduler, which only reorders instructions to avoid load-use stalls, and each processes the same number of elements per loop iteration. Because the core has no LH instruction, the packed FIR stores both even- and odd-aligned copies of the input, and this extra memory is charged to S1, S2, and X. A run is timed from reset release until the final spin instruction first reaches EX. We detect this in EX rather than in IF because IF already fetches the spin address on the wrong path before the last branch resolves.

LISTING 2. Core of the dot kernel in S0 and X (simplified illustration, not generator output). With packed data, the same four instructions perform two MACs instead of one.

```
# S0: one int16 per word
lw   t0, 0(a)
lw   t1, 0(b)
mul  t2, t0, t1
add  acc, acc, t2
# X: two int16 per word
lw   t0, 0(a)
lw   t1, 0(b)
xdotp16 t2, t0, t1   # a.lo*b.lo + a.hi*b.hi
add  acc, acc, t2
```

### B. Results

Table VII gives RTL-simulation results, and Fig. 3 shows the cycle counts relative to S0. In all 12 programs, the data-memory results match the golden model word for word. XDOTP16 is 1.53–1.81× faster than S0 and 2.06–2.12× faster than S2. The cycles beyond the dynamic instruction count (33, 17, and 65 for dot, fir, and matmul) are identical for the four variants of each kernel: every variant executes the same number of taken branches and jumps (15, 7, and 31) and none stalls, so this overhead comes from pipeline fill and branch penalties that packing does not change. The speedup thus comes entirely from the shorter instruction stream: X executes 1.83×, 1.56×, and 1.87× fewer instructions than S0. It stays below 2× because loads, pointer updates, and branches remain.

TABLE VII
KERNEL RESULTS (RTL SIMULATION)

| Kernel | Var. | Static words | Dyn. instr. | Cycles | vs S0 | vs S2 |
| --- | --- | --- | --- | --- | --- | --- |
| dot | S0 | 41 | 565 | 598 | 1.00× | 1.21× |
| | S1 | 57 | 821 | 854 | 0.70× | 0.85× |
| | S2 | 49 | 693 | 726 | 0.82× | 1.00× |
| | **X** | **25** | **309** | **342** | **1.75×** | **2.12×** |
| fir | S0 | 56 | 363 | 380 | 1.00× | 1.35× |
| | S1 | 89 | 564 | 581 | 0.65× | 0.88× |
| | S2 | 77 | 496 | 513 | 0.74× | 1.00× |
| | **X** | **37** | **232** | **249** | **1.53×** | **2.06×** |
| matmul | S0 | 67 | 1,724 | 1,789 | 1.00× | 1.16× |
| | S1 | 91 | 2,300 | 2,365 | 0.76× | 0.88× |
| | S2 | 79 | 2,012 | 2,077 | 0.86× | 1.00× |
| | **X** | **39** | **924** | **989** | **1.81×** | **2.10×** |

Speedup = baseline cycles ÷ variant cycles. dot: 128 elements; fir: 8 taps, 16 outputs; matmul: 8×8. Dyn. instr. = instructions executed by the golden model before the final spin instruction.

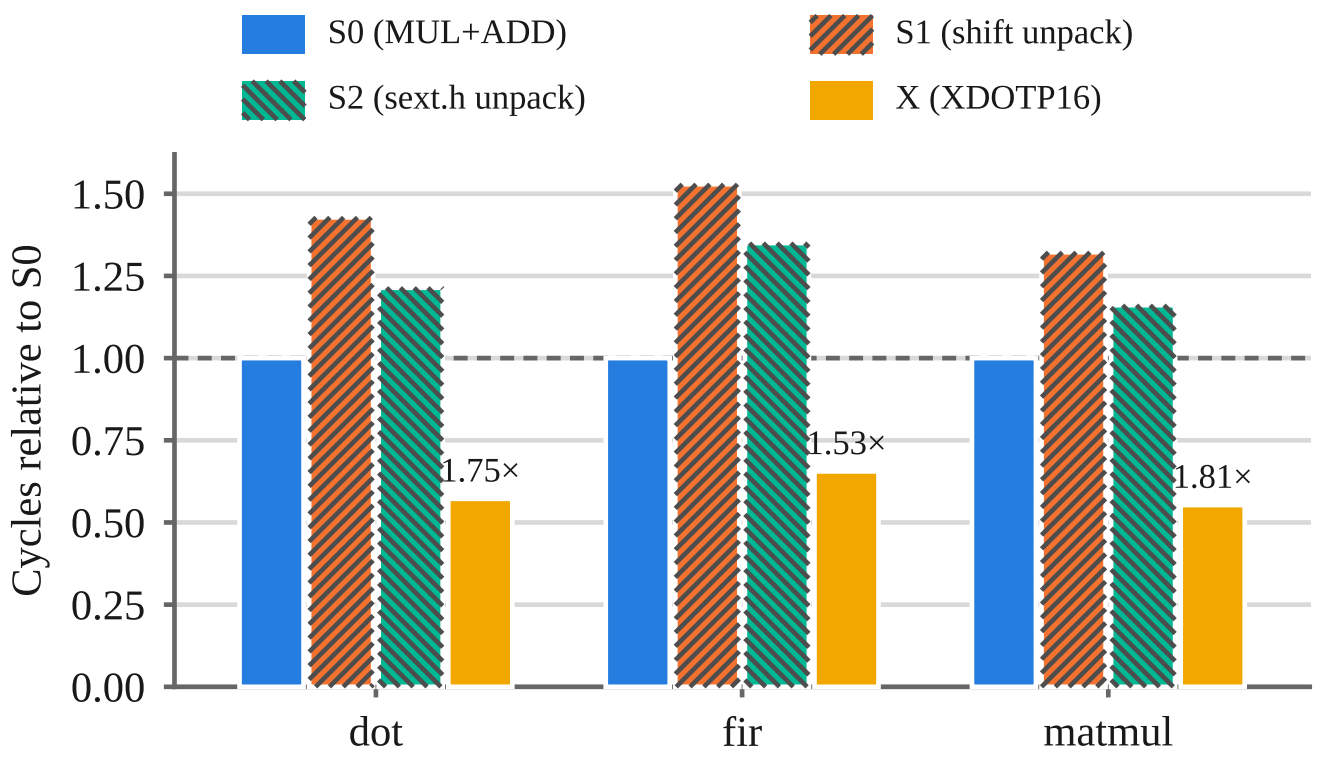

Fig. 3. Cycle counts relative to S0 (RTL simulation; lower is faster). The labels give the speedup of X over S0. Exact values are in Table VII.

Packing without XDOTP16 is slower than S0 (S1 runs at 0.65–0.76× the speed of S0) because unpacking adds instructions; packing pays off only together with XDOTP16. Measured in MACs per cycle, X reaches 0.374, 0.514, and 0.518 on dot, fir, and matmul, against 0.214, 0.337, and 0.286 for S0. Its static code is also the smallest of the four variants (25 versus 41 words for dot). These ratios depend on this core (single issue, single-cycle multiply, no LH) and should not be generalized.

### *C. Board Timing and Cross-Check*

To check the simulated cycle counts on hardware without a cycle counter, each program also exists in a repeated form, in which an outer loop with counter x31 executes the kernel $R$ times. In simulation, the difference between the $R = 3$ and $R = 2$ versions, i.e., the period of one repetition, is constant and equals the single-run count plus one cycle. On the board, the PS times a run with time.perf_counter(), $R$ is chosen so that a run takes about 0.5 s, and the cycles per repetition are computed as elapsed time × PL clock ÷ $R$, using the clock frequency read back from PYNQ (99.999 MHz).

Table VIII compares these values with the simulated repetition period. The ratios lie between 1.00017 and 1.00021: the board exceeds simulation by at most 0.021%, well within the 2% tolerance of the test. We attribute the excess, about 0.1 ms per 0.5 s run, to detecting the end of the run by polling over MMIO. The same 12 programs also leave DMEM identical to the golden model; the board thus confirms both the results and the cycle counts of simulation.

TABLE VIII
BOARD CYCLES PER REPETITION VS. SIMULATION (99.999 MHZ)

| Kernel | Var. | R | Board | Sim. | Ratio |
|---|---|---|---|---|---|
| dot | S0 | 83,472 | 599.12 | 599 | 1.00020 |
| | S1 | 58,480 | 855.15 | 855 | 1.00018 |
| | S2 | 68,776 | 727.13 | 727 | 1.00017 |
| | X | 145,773 | 343.06 | 343 | 1.00018 |
| fir | S0 | 131,234 | 381.07 | 381 | 1.00018 |
| | S1 | 85,911 | 582.12 | 582 | 1.00021 |
| | S2 | 97,276 | 514.09 | 514 | 1.00017 |
| | X | 200,000 | 250.04 | 250 | 1.00017 |
| matmul | S0 | 27,933 | 1,790.32 | 1,790 | 1.00018 |
| | S1 | 21,133 | 2,366.41 | 2,366 | 1.00017 |
| | S2 | 24,062 | 2,078.37 | 2,078 | 1.00018 |
| | X | 50,505 | 990.17 | 990 | 1.00017 |

Board = elapsed time × clock ÷ R; Sim. = simulated period of one repetition (single run + 1 cycle).

### *D. Implementation Results*

The full system (PS, AXI interconnect, memories, and CPU IP) was implemented in Vivado 2022.2 at 100 MHz. It uses 4,650 LUTs (352 as distributed RAM), 3,691 registers, 2 RAMB36, and 5 DSP48E2. All user-specified timing constraints are met, with a worst negative slack (WNS) of +1.979 ns and a worst hold slack (WHS) of +0.015 ns. The setup-critical path runs from the EX forwarding multiplexer through the multiplier DSP slices to the ALU result (7.745 ns data-path delay, 19 logic levels). The total on-chip power estimated by Vivado is 2.641 W; this figure includes the PS and was not measured.

Table IX traces the system-level results across IP versions. XDOTP16 was added in version 1.3; version 1.5 moved IMEM and DMEM from LUT-based memory into block RAM inside the CPU IP, and version 1.6 moved them out of the IP into block-memory IPs reachable from the PS. The critical path stayed in the EX forwarding–DSP–ALU-result path throughout; its data-path delay was 7.594 ns in version 1.5 and 7.745 ns in version 1.6. Each version mixes several changes, so these system-level differences cannot be attributed to XDOTP16; we measure its cost separately in Section V-E. The hold slack is small in every version and may vary between implementation runs. A frequency of about 125 MHz estimated from the WNS has not been implemented or verified; we sign off only at 100 MHz.

TABLE IX
SYSTEM-LEVEL RESULTS ACROSS IP VERSIONS (100 MHZ)

| Metric | MUL only | 1.3/1.4 | 1.5 | 1.6 |
|---|---|---|---|---|
| XDOTP16 | No | Yes | Yes | Yes |
| IMEM/DMEM | — | LUT RAM | BRAM in IP | External BRAM |
| CLB LUTs | — | 3,877 | 3,286 | 4,650 |
| CLB registers | — | 2,174 | 2,160 | 3,691 |
| LUTs as dist. RAM | — | 864 | 352 | 352 |
| RAMB36 | — | 0 | 2 | 2 |
| DSP48E2 | 3 | 5 | 5 | 5 |
| WNS (ns) | +1.995 | +1.977 | +2.125 | +1.979 |
| WHS (ns) | +0.010 | +0.001 | +0.019 | +0.015 |
| Power, est. (W) | — | 2.613 | 2.628 | 2.641 |

Routed Vivado reports of the full block design, including the PS. For the MUL-only version, only WNS, WHS, and the DSP count were recorded.

### *E. Cost of XDOTP16: Controlled Ablation*

System-level numbers mix the cost of XDOTP16 with unrelated changes, such as the memory-interface changes made after XDOTP16 was added. To isolate it, we derive two variants from the same RTL of version 1.6: ON is the unmodified design, and OFF forces the XDOTP16 result to zero in the ALU and decodes custom-0 as illegal, which lets synthesis remove the unit. Nothing else differs. We synthesized and implemented each variant of the CPU IP out of context in Vivado 2022.2 non-project mode for the xczu5eg-sfvc784-1-i part, with 10 ns and 6 ns clock constraints and three directive settings (Default, Explore, and ExtraTimingOpt), 12 runs in total; Table X lists all of them.

TABLE X
CPU IP WITH (ON) AND WITHOUT (OFF) XDOTP16, ALL 12 OUT-OF-CONTEXT RUNS

| Clock | Directives | LUT OFF | LUT ON | WNS OFF | WNS ON |
|---|---|---|---|---|---|
| 10 ns | Default | 2,803 | 2,765 | +2.606 | +2.271 |
| | Explore | 2,803 | 2,765 | +2.606 | +2.271 |
| | ExtraTimingOpt | 2,804 | 2,764 | +2.472 | +2.133 |
| 6 ns | Default | 2,821 | 2,777 | +0.265 | +0.054 |
| | Explore | 2,821 | 2,777 | +0.265 | +0.054 |
| | ExtraTimingOpt | 2,846 | 2,890 | +0.232 | −0.686 |

CPU IP only (no PS, AXI interconnect, or memories); not comparable with the system-level figures of Section V-D. WNS in ns. ExtraTimingOpt placement is paired with NoTimingRelaxation routing. In every run, OFF uses 3 DSP48E2 and ON 5; OFF uses 1,611–1,612 registers and ON 1,608; both use 352 LUTs as distributed RAM; and the WHS is between +0.020 and +0.050 ns.

XDOTP16 adds exactly two DSP48E2 slices, one per product. With the Default directives at 100 MHz, LUT and register counts are slightly lower with XDOTP16 (2,765 versus 2,803 LUTs, −1.4%; 1,608 versus 1,612 registers, −0.2%). The sign of the LUT difference is not even stable. ON uses fewer LUTs than OFF in five configurations and 44 more in the sixth, and at the same clock period LUT counts vary by up to 4.1% across directives. Table XI shows where the Default-run differences appear. The ALU module keeps 15 LUTs in both variants and differs only in its DSP count, whereas the LUT difference falls on the pipeline-register modules, mainly

id_ex_reg (−29) and if_id_reg (−8); the four-register difference is also in id_ex_reg. Synthesis merges ALU selection and forwarding logic across module boundaries into these registers (id_ex_reg alone holds more than 1,100 LUTs for about 200 registers), so per-module counts reflect optimization choices rather than the XDOTP16 datapath. We treat differences below 1.5% as optimization noise and conclude that the LUT and register cost of XDOTP16 is too small to measure.

TABLE XI
LUTs per Module With and Without XDOTP16 (100 MHz, Default)

| Module | OFF | ON | Δ |
| --- | --- | --- | --- |
| id_ex_reg | 1,144 | 1,115 | −29 |
| if_id_reg | 160 | 152 | −8 |
| ex_mem_reg | 76 | 75 | −1 |
| mem_wb_reg | 230 | 229 | −1 |
| regfile | 576 | 576 | 0 |
| alu (DSP48E2) | 15 (3) | 15 (5) | 0 (+2) |
| AXI4-Lite wrapper | 612 | 613 | +1 |
| Total (CPU IP) | 2,803 | 2,765 | −38 |

From utilization_hier.rpt. The imm_gen module (4 LUTs in both variants) is omitted. The wrapper row is logic outside the pipeline, including the 352 LUTs used as distributed RAM. Module counts sum to more than the total because Vivado combines LUTs across the hierarchy.

Because ON has the lower WNS in all six configurations, we examined the worst paths. At 100 MHz, both variants share the same critical-path structure: the forwarding multiplexer, two cascaded DSP48E2 slices of the 32×32 MUL, a CARRY8 chain, result selection, and the EX/MEM register. The XDOTP16 multipliers are not on this path. The 0.335 ns difference is almost entirely logic delay (4.203 versus 3.867 ns, with 3.506 versus 3.508 ns of routing) at a different endpoint, bit 31 of the ALU result instead of bit 21, which takes a second CARRY8 stage. For this reason we do not attribute the difference to the XDOTP16 datapath itself, although we cannot rule out an indirect effect, for example of the extra input to result selection on how synthesis maps the MUL result path. Either way, both variants keep more than 2.1 ns of slack at 100 MHz. At 166.7 MHz, both variants close timing with the Default and Explore directives, but ON fails with the ExtraTimingOpt directives (WNS −0.686 ns). At this frequency the design is near its limit; the MUL path is the first target for raising the clock.

### *F. PS Access While the Core Runs*

Because the memories are dual-ported, the PS can read and write them while the core runs. The only hazard is an access by both ports to the same address in the same cycle. We test five scenarios on the board at 100 MHz (24 test items, all passing) and separate those that avoid such collisions by construction from those that cannot (Table XII).

TABLE XII
Concurrent PS Access During Execution (Board)

| Scenario | Collision | Result |
| --- | --- | --- |
| A: DMEM mailbox | Avoided | Core waits for flag; a+b and a×b correct |
| B: IMEM patch ahead of PC | Avoided | Patched instructions take effect |
| C: IMEM hot patch of a loop | Certain | 30 trials, 0 failures |
| D: PS traffic to unused areas | Avoided | 7,485 accesses; xorshift32 result and PS data correct |
| E: PS polls a counter | Possible | 3,000 reads, no counter regression |

These results rule out only garbage reads in these tests; they do not prove that collisions are safe. In simulation, the behavioral memory model returns the old value on a same-cycle read and write. The memories on the board, however, are configured in Write First mode, in which a read of an address that the other port writes in the same cycle is not guaranteed to return valid data [15, Ch. 3]. The board tests cannot tell whether a colliding read returned the old or the new value: in E an old value still leaves the counter monotonic, and in C an old jump only costs one more loop iteration. Loading memories while the core is held in reset remains the safe procedure.

## VI. Problems Found Only on the Board

### *A. Overwritten Default Program*

On the first board run after XDOTP16 was added, the first seven XDOTP16 write-backs were correct, but the program never reached its final spin loop. The PC kept increasing, the last 130-odd trace entries were NOPs, and 94 write-backs occurred instead of 102. The cause was the initialization of the default IMEM contents: the 136-word program was written first, and a loop then filled NOPs from word 115, the length of the earlier MUL test program, overwriting words 115–135. Simulation had missed this because the board-program testbench loaded the program from a file, which replaced the synthesized default contents. Feeding the suspected state (the first 115 words of the new program followed by NOPs) to simulation reproduced the 256-cycle board trace entry for entry and confirmed the cause. The array is now filled with NOPs before the program is written. A new testbench checks the synthesized contents directly; it reports 21 failures on the old code and none on the fix.

### *B. IMEM Word 0 Corrupted by PS Loads*

In version 1.6, tests that ran the boot program passed, but tests in which the PS loaded a new program into IMEM (L4, L5, L6a, L7, and L8) lost exactly one write-back. For the program addi x1,x0,42; addi x2,x0,1; sub x3,x1,x2; sw x3,0(x0), the trace showed only x2 = 1 and x3 = −1, and DMEM[0] held 0xFFFFFFFF instead of 41: the first instruction had no effect. We narrowed the cause in five steps. (1) Reading IMEM back showed a NOP (0x00000013) in word 0 and correct words after it. (2) Rewriting word 0 alone after loading made the program run correctly, so the core’s read path was sound. (3) Writing a 1,024-word pattern showed that only word 0 differed, and that it held the first word of the last 16-byte group written: each 16-byte-aligned write apparently also wrote word 0. (4) The same batch write to DMEM was correct. (5) A Tcl script that printed every differing configuration property of the IMEM and DMEM block-memory and controller IPs found one difference apart from the component names and the memory-initialization (COE) file settings: the IMEM Enable Port Type was Always Enabled instead of Use ENA Pin [15].

Changing this setting and regenerating the bitstream, without repackaging the CPU IP, made all 52 test items pass. We have not confirmed the mechanism with an on-chip logic analyzer; our hypothesis is that, without an enable pin, the memory accepts a write while the controller is still updating the address at the start of a transfer. Simulation could not reveal the problem because the behavioral memory model of our system testbench does not include this interaction between the controller and the enable pin. The case also shows why the board tests load programs that differ from the boot contents: a test that only runs the boot program cannot see an error confined to one address.

### *C. PL Clock Different from the Block Design*

PYNQ reported a PL clock of 187.498 MHz instead of the 100 MHz set in the block design. The benchmark exposed this. Converted with 187.498 MHz, board and simulated cycle counts agreed within 0.07%; with 100 MHz the ratio would have been about 1.87. Reading the clock-control registers of the PS [19] showed that PL0 was sourced from the IOPLL rather than from the RPLL (800 MHz ÷ 8) specified in the block design; with the same divider of 8, this implies an IOPLL frequency of about 1,500 MHz. The PLL source comes from the PS boot configuration, and loading a bitstream only applies the dividers. Earlier board tests were thus probably run at about 187.5 MHz, outside the 100 MHz timing sign-off; they validated function and cycle counts, not timing. The notebooks now set the clock to 100 MHz explicitly and read it back. All board results in this paper were rerun at that frequency.

### *D. Which Layer Found Which Problem*

Table XIII summarizes where each problem was found. The board revealed three problems that our simulation layers had missed: a vendor-IP configuration error and a clock-source difference, which our simulation models do not represent, and wrong synthesized memory contents, which a testbench now checks. The directed testbenches caught a hazard fault that the arch-test cases run for it did not. Of the nine mutants that arch-test catches, we ran only the MUL mutant through the directed testbenches, and tb_zbb_prog catches it as well, so we do not claim that arch-test found anything the testbenches would have missed.

TABLE XIII
WHICH LAYER FOUND WHICH PROBLEM

| Problem | Found by | Why other layers missed it |
| --- | --- | --- |
| Default IMEM contents overwritten | Board trace | Testbench loaded the program from a file |
| IMEM word 0 overwritten by PS loads | Board (L4, L5, L6a, L7, L8) | Memory model lacks the controller–enable interaction |
| PL clock at 187.5 MHz | Board benchmark | Simulation and timing analysis assume the constrained clock |
| Load-use stall disabled (mutant) | Directed TBs | The two arch-test cases run for it pass |
| Other nine mutants (Table V) | arch-test (MUL also tb_zbb_prog) | — |

## VII. LIMITATIONS AND CONCLUSION

The core implements only a subset of RV32I with 4 KB memories, which also keeps the benchmarks small. The benchmarks are integer kernels without saturation or quantization. The riscv-arch-test suite has been run only in simulation with 2 MB memories, because its programs and signatures exceed 4 KB. Passing these tests in simulation does not constitute RISC-V certification, and the Zbb references come from QEMU rather than from official signatures. Ten injected faults are not a complete fault model. Power figures are tool estimates, the hold slack is small, and no formal verification has been performed. The mechanism behind the IMEM configuration problem remains a hypothesis, and simultaneous PS and core accesses to the same memory word have been tested only in the limited scenarios above.

We integrated XDOTP16, a packed-INT16 dot-product instruction, into a five-stage RISC-V pipeline on a Zynq UltraScale+ FPGA. As a plain two-source R-type instruction, it required no change to the forwarding or hazard logic. It speeds up three integer kernels by 1.53–1.81× over a scalar baseline, entirely by executing fewer instructions. The cost is two DSP48E2 slices, with no measurable LUT or register overhead, and the instruction does not appear on the critical path. The board found problems that our simulation layers had missed, and the directed testbenches caught a hazard fault that the arch-test cases run for it did not. Future work includes an accumulating variant, running the arch-test suite on the board, and pipelining the multiplier path to raise the clock frequency.

## ACKNOWLEDGMENT

The authors thank the Department of Computer Science and Information Engineering, Providence University, for providing the PYNQ-ZU board. The authors used Claude (Anthropic) for language polishing and grammar checking, as English is not their native language, and for brainstorming and discussing possible causes of bugs during debugging. The authors made all design decisions, implemented and tested all changes, and verified all AI-assisted content. The authors take full responsibility for this paper.

## REFERENCES

[1] J. L. Hennessy and D. A. Patterson, “A new golden age for computer architecture,” *Commun. ACM*, vol. 62, no. 2, pp. 48–60, Feb. 2019.

[2] A. Waterman and K. Asanović, Eds., *The RISC-V Instruction Set Manual, Volume I: Unprivileged ISA*, Document Version 20191213. RISC-V International, Dec. 2019.

[3] RISC-V International, “‘B’ extension for bit manipulation, version 1.0.0,” in *The RISC-V Instruction Set Manual, Volume I: Unprivileged Architecture*, ver. 20240411, 2024.

[4] M. Gautschi *et al.*, “Near-threshold RISC-V core with DSP extensions for scalable IoT endpoint devices,” *IEEE Trans. Very Large Scale Integr. (VLSI) Syst.*, vol. 25, no. 10, pp. 2700–2713, Oct. 2017.

[5] OpenHW Group, “CORE-V instruction set custom extensions,” in *CV32E40P User Manual*. Accessed: Dec. 4, 2026. [Online]. Available: https://github.com/openhwfoundation/cv32e40p

[6] Arm Ltd., *ARMv7-M Architecture Reference Manual*, ARM DDI 0403D, 2010, Sec. A7.7 (SMUAD, SMUADX).

[7] YosysHQ, “PicoRV32 – a size-optimized RISC-V CPU.” Accessed: Dec. 4, 2026. [Online]. Available: https://github.com/YosysHQ/picorv32

[8] SpinalHDL, “VexRiscv: An FPGA-friendly 32-bit RISC-V CPU implementation.” Accessed: Dec. 4, 2026. [Online]. Available: https://github.com/SpinalHDL/VexRiscv

[9] lowRISC, “Ibex RISC-V core.” Accessed: Dec. 4, 2026. [Online]. Available: https://github.com/lowRISC/ibex

[10] RISC-V International, “RISC-V P Packed SIMD Extension (working draft).” Accessed: Dec. 4, 2026. [Online]. Available: https://github.com/riscv/riscv-p-spec

[11] RISC-V International, “riscv-arch-test: RISC-V Architectural Certification Tests (ACTs).” Accessed: Dec. 4, 2026. [Online]. Available: https://github.com/riscv/riscv-arch-test

[12] Y. Jia and M. Harman, “An analysis and survey of the development of mutation testing,” *IEEE Trans. Softw. Eng.*, vol. 37, no. 5, pp. 649–678, Sep./Oct. 2011.

[13] D. A. Patterson and J. L. Hennessy, *Computer Organization and Design RISC-V Edition*, 2nd ed. Cambridge, MA, USA: Morgan Kaufmann, 2020.

[14] AMD, *UltraScale Architecture DSP Slice User Guide*, UG579, v1.11, Aug. 2021.

[15] AMD, *Block Memory Generator v8.4 LogiCORE IP Product Guide*, PG058, Aug. 2021.

[16] AMD, *AXI Block RAM (BRAM) Controller v4.1 LogiCORE IP Product Guide*, PG078, May 2019.

[17] PYNQ Project, “PYNQ: Python productivity for Zynq.” Accessed: Dec. 4, 2026. [Online]. Available: https://pynq.readthedocs.io

[18] QEMU Project, “QEMU,” version 8.2.2. Accessed: Dec. 4, 2026. [Online]. Available: https://www.qemu.org

[19] AMD, *Zynq UltraScale+ Device Technical Reference Manual*, UG1085, v2.5, Mar. 2025.